%% file: main.tex
\documentclass[11pt]{article}
\usepackage[letterpaper, top=1in, bottom=1in, left=1in, right=1in]{geometry}
\usepackage{amsfonts, amsmath, amsthm, amssymb}
\usepackage{enumitem, graphicx, xcolor, tikz}
\usepackage{xurl}
\usepackage[T1]{fontenc}
\usepackage{lmodern}
\usepackage{microtype}

\usepackage[pagebackref=true,colorlinks]{hyperref}
	\hypersetup{linkcolor=[rgb]{.7,0,.7}}
	\hypersetup{citecolor=[rgb]{.5,0,.5}}
	\hypersetup{urlcolor=[rgb]{.7,0,.7}}

\newtheorem{theorem}{Theorem}[section]
\newtheorem{lemma}[theorem]{Lemma}

\newtheorem{proposition}[theorem]{Proposition}

\theoremstyle{definition}
\newtheorem{definition}[theorem]{Definition}
\newtheorem{remark}[theorem]{Remark}

\newcommand{\abs}[1]{\left|#1\right|}		
\newcommand{\E}{\mathop{\mathbb{E}}}  		
\newcommand{\F}{\mathbb{F}}					

\newcommand{\mc}{\mathcal}

\newcommand{\eps}{\epsilon}
\newcommand{\set}[1]{\left\{ #1 \right\}}   
\newcommand{\brac}[1]{\left( #1 \right)}    
\newcommand{\up}[1]{^{(#1)}}

\newcommand{\val}{\textnormal{val}} 	 			
\newcommand{\ts}{\textsuperscript}					
\newcommand{\supp}{\textnormal{supp}}				
\newcommand{\HJ}{\textnormal{HJ}}					
\newcommand{\ext}{\textnormal{ext}}					

\let\oldparagraph\paragraph
\renewcommand{\paragraph}[1]{\oldparagraph{#1.}}

\title{Exponential Parallel Repetition for All Multiplayer Games:\\ An Exposition}

\author{Kunal Mittal\thanks{Google Research, Mountain View. Email: {\tt kunalmittal@google.com}.}}
\date{}

\begin{document}

\maketitle

\begin{abstract}
We give an exposition of a theorem of Gemini (2026), which says that for every finite $k$-player game $G$ ($k \geq 2$) with value $\val(G) < 1$, the value of its $n$-fold parallel repetition decays exponentially fast in $n$:
\[
  \val(G^n) \leq \exp(-cn)
\]
for all $n\geq 1$, where $c = c(G) > 0$ is a constant depending on the base game $G$.

The proof presented here proceeds in two steps.
First, a Cauchy--Schwarz-based player-cloning transformation is used to reduce parallel repetition to a problem about the constant-sized base game $G$; a similar transformation was used in the recent work of Braverman and Minzer (2026) to prove exponential decay for multiplayer XOR games.
Second, a Ramsey-theoretic argument, using the Hales--Jewett theorem and adapted from a construction of Ne\v{s}et\v{r}il and R\"{o}dl (1979, 1981), resolves this problem.

\bigskip
\noindent\textbf{AI Usage:} Google Gemini was used to better understand the proof and to help with the writing of this manuscript.
\end{abstract}


\section{Introduction}\label{sec:intro}

A $k$-player game $G = (\mc X, \mc A, \mu, V)$ consists of finite nonempty question and answer sets $\mc X_i$ and $\mc A_i$ for each player $i \in \set{1,\dots,k}$, with products $\mc X = \prod_{i=1}^k \mc X_i$ and $\mc A = \prod_{i=1}^k \mc A_i$, a probability distribution $\mu$ over $\mc X$, and a predicate $V: \mc X \times \mc A \to \set{0, 1}$.
The game proceeds as follows: a verifier samples a question tuple $x = (x_1, \dots, x_k) \sim \mu$ and sends $x_i$ to player $i$; without communicating, each player $i$ responds with an answer $a_i \in \mc A_i$, and the verifier accepts if $V(x, a) = 1$, where $a = (a_1,\dots,a_k) \in \mc A$.
The \emph{value} $\val(G)$ is defined to be the maximum acceptance probability over all player strategies; by averaging, shared randomness does not increase $\val(G)$, so it suffices to consider deterministic strategies $(f_i: \mc X_i \to \mc A_i)_{i=1}^k$.

The \emph{$n$-fold parallel repetition}, denoted $G^n$, is a game where the players play, and try to win, $n$ independent copies of $G$ in parallel.
More precisely, the verifier independently samples $x\up{j} = (x\up{j}_1, \dots, x\up{j}_k) \sim \mu$ for each $j=1,\dots,n$, and sends $(x\up{1}_i, \dots, x\up{n}_i) \in \mc X_i^n$ to player $i$; without communicating, each player $i$ responds with $(a\up{1}_i, \dots, a\up{n}_i) \in \mc A_i^n$, and the verifier accepts if $V(x\up{j}, a\up{j}) = 1$ for all $j=1,\dots,n$, where $a\up{j} = (a\up{j}_1, \dots, a\up{j}_k)$.

For any game $G$, it holds that $\val(G^n)\geq \val(G)^n$, since the players can achieve this value by repeating an optimal strategy for $G$ in each of the $n$ coordinates. However, in the game $G^n$, each player's answers may depend jointly on all $n$ of their questions, and it turns out that $\val(G^n)$ can strictly exceed $\val(G)^n$~\cite{For89, Fei91}.
Nevertheless, a central conjecture asked whether $\val(G^n)$ always decays exponentially in $n$ whenever $\val(G) < 1$~\cite{FRS94, FL92}.
This conjecture was recently resolved by Google Gemini~\cite{Gem26}.
In this note, we give a short exposition of this result, using the classical coloring Hales--Jewett theorem.

\begin{theorem}[\cite{Gem26}]\label{thm:main}
For every $k \geq 2$ and every $k$-player game $G$ with $\val(G) < 1$, there exists a constant $c = c(G) > 0$ such that for all $n\geq 1$, it holds that \[\val(G^n) \leq \exp(-cn).\]
\end{theorem}

\begin{remark}[On the constant $c(G)$]\label{rem:constant}
In this exposition, we make no attempt to optimize the decay rate $c$, and instead focus on providing the simplest qualitative proof.
We refer the reader to~\cite{Gem26} for a Hales--Jewett-free proof that achieves better quantitative bounds.

That work also shows that for $k \geq 4$ players, a polynomial dependence of $1/c$ on the question-set size $\max_{i} \abs{\mc X_i}$ is unavoidable, even when the answer sizes and $1 - \val(G)$ are constant; this is in contrast to $2$-player games~\cite{Raz98}, where upper bounds independent of the question-set sizes are known.
For completeness, we include a short proof of a qualitative question-size lower bound in Appendix~\ref{app:q-dep}.
\end{remark}

\paragraph{Background}
Following early results for restricted classes of $2$-player games~\cite{CCL92, FK00}, Raz's~\cite{Raz98} breakthrough result settled the $2$-player case in full generality, proving an exponential decay bound $\val(G^n) \leq \exp\bigl(-\Omega(\eps^{32}n/\log\abs{\mc A})\bigr)$, where $\eps = 1 - \val(G)$ and $\mc A$ is the product answer set; subsequent works simplified the proof and sharpened the quantitative bounds~\cite{Hol09, BRRRS09, Rao11, RR12, DS14, BG15}, while complementary lower bounds showed that answer-size dependence is necessary~\cite{FV02} and that strong parallel repetition fails~\cite{Raz11}.
Two-player parallel repetition and its techniques have found wide-ranging applications across multi-prover interactive proofs, PCPs and hardness of approximation, and communication complexity, as well as connections to quantum information and high-dimensional geometry; the reader is referred to the survey~\cite{Raz10} for an overview.

For $k \geq 3$ players, the conjecture remained open for over three decades.
The only general bound, due to Verbitsky~\cite{Ver96}, showed that $\val(G^n) \to 0$ as $n \to \infty$ whenever $\val(G) < 1$ by reducing to the density Hales--Jewett theorem~\cite{FK91}, yielding inverse-Ackermann decay via the quantitative bounds of~\cite{Pol12}.
Stronger decay bounds, ranging from iterated-logarithmic to exponential (and often quantitatively stronger than those known for general games), were obtained for many structured classes of multiplayer games: free, expanding, anchored, and playerwise-connected games~\cite{DHVY17, BVY17, GHMRZ22}; the $3$-player GHZ game~\cite{GHZ89}, GHZ-supported games, and all $3$-player games with binary inputs~\cite{HR20, GHMRZ21, GHMRZ22, GMRZ22, Mit25thesis, BKM26, LLM26}; $k$-player projection games~\cite{BBKLM24}; certain $3$-player XOR games and games without Abelian embeddings~\cite{BBKLM25, BBKLMM26}; and, most recently, all $k$-player XOR games~\cite{BM26}.
Multiplayer parallel repetition has also been studied for non-signaling strategies~\cite{LW16, HY19}, and has connections to super-linear lower bounds for non-uniform Turing machines~\cite{MR21}, number-on-forehead communication complexity~\cite{DHVY17}, and high-dimensional extremal combinatorics~\cite{FV02, HHR16, Mit25}.


\subsection{Proof Overview}\label{sec:overview}
Consider a $k$-player game $G=(\mc X, \mc A, \mu, V)$ with value $\val(G)<1$.

Observe that if $G$ has a question $x\in \supp(\mu)$ with no winning answer, i.e., $V(x,a)=0$ for each $a\in \mc A$, then its $n$-fold parallel repetition loses whenever that question is sampled in any of the $n$ coordinates; this immediately proves that $\val(G^n) \leq \exp(-\Omega(n))$.

In Section~\ref{sec:cloning}, we transform any game $G$, by repeatedly applying \emph{player-cloning} steps, into a game $H$ (on a larger player set) of the above form, and deduce a bound on $\val(G^n)$ using the exponential decay of $\val(H^n)$.
The basic player-cloning step on $G$ is defined as follows: fix a subset $J \subseteq [k]$ of the players, sample their questions, independently draw two copies of the remaining questions conditioned on these, and give the questions to $2k-\abs{J}$ distinct players; the new predicate simply requires both copies of the game $G$ to win.
This step commutes with parallel repetition and, by Cauchy--Schwarz, sends a game of value $v$ to one of value at least $v^2$.
Thus it suffices to show that $G$ is \emph{refutable}, meaning that finitely many cloning steps yield a game having a supported question with no winning answer (Proposition~\ref{prop:refutable}).
To illustrate refutability on a concrete example, in Appendix~\ref{app:anti-corr} we refute the $3$-player anti-correlation game in just three cloning steps.

To show that $G$ is refutable, we start with $\abs{\supp(\mu)}$ independent clones of $G$, asking all questions in the support simultaneously; since $\val(G) < 1$, a winning answer can exist only if different copies of a player $i$ receiving the same question $u$ give different answers.
In Sections~\ref{sec:refutable} and~\ref{sec:drop}, we synchronize one player--question pair $(i, u)$ at a time: we pass to a new cloned game and question such that any winning answer yields a winning answer in the previous game where player $i$ gives a single answer to $u$ (while preserving consistency on other pairs).
To synchronize $\abs{\mc A_i}$ possible answers across $m \geq 2$ copies receiving $u$, we expand into a grid game of dimension $N = \HJ(m, \abs{\mc A_i})$, the Hales--Jewett number, so that player $i$'s answers contain a monochromatic line.
Because the line's direction depends on those answers, we clone the grid into $N$ copies, effectively asking the question along all $N$ coordinate directions at once.
Repeating over all pairs $(i, u)$ leaves no winning answer, since one would give a single strategy winning all of $\supp(\mu)$.

\paragraph{Origins of the proof ingredients}
The Cauchy--Schwarz player-cloning step builds on conditioning arguments in~\cite{BKM26, BBKLM24, BBKLM25} and closely mirrors the player-gluing operation introduced by Braverman and Minzer~\cite{BM26} for $k$-player XOR games, retaining the conditioned players rather than canceling them by linearity.
Iterating such steps yields hypergraphs satisfying a weak form of Sidorenko's inequality~\cite{Sid93}, the viewpoint taken in~\cite{Gem26}.
Once cloning reduces parallel repetition to the base game, the density Hales--Jewett theorem used in~\cite{Ver96} can be replaced by the coloring Hales--Jewett theorem~\cite{HJ63}, applied one player--question pair at a time by adapting the partite construction of Ne\v{s}et\v{r}il and R\"{o}dl~\cite{NR79, NR81}.

\section{Preliminaries}\label{sec:prelims}

For an integer $n \geq 1$, we use $[n]$ to denote the set $\set{1, \dots, n}$.

\subsection{Multiplayer Games}
For a $k$-player game $G = (\mc X, \mc A, \mu, V)$, the support of $\mu$ is $\supp(\mu) = \set{x \in \mc X : \mu(x) > 0}$, and its elements are called \emph{supported} questions.
We say an answer $a \in \mc A$ \emph{wins} a question $x \in \mc X$ if $V(x, a) = 1$.
For a deterministic strategy $f = (f_1, \dots, f_k)$ with $f_i: \mc X_i \to \mc A_i$, we write $f(x) = (f_i(x_i))_{i \in [k]}$.
The value of the game is $\val(G) = \max_f \Pr_{x \sim \mu}[f(x) \text{ wins } x]$, and $\val(G) < 1$ means no deterministic strategy wins every question in $\supp(\mu)$.

For $n \geq 1$, the parallel repetition $G^n$ is the $k$-player game with question sets $\mc X_i^n$, answer sets $\mc A_i^n$, question distribution $\mu^n$, and winning condition requiring all $n$ coordinates to win in $G$.
Throughout, we use $x \in \mc X$ and $a \in \mc A$ for questions and answers of the base game $G$, and use $y$ and $b$ for questions and answers of larger games constructed from $G$ (which have multiple copies of its $k$ players).
We say that questions $y_1, \dots, y_L$ (or answers $b_1, \dots, b_L$) in a game \emph{agree on} a subset $J$ of its players if they all have the same entry for every player in $J$.

\subsection{The Hales--Jewett Theorem}

\begin{definition}[Combinatorial and axis lines]\label{def:line}
For integers $m \geq 2$ and $N \geq 1$, a \emph{combinatorial line} in $[m]^N$ is a sequence of $m$ points $w_1, \dots, w_m \in [m]^N$ such that for every coordinate $j \in [N]$, either $(w_1)_j=(w_2)_j=\dots=(w_m)_j$ or $((w_1)_j,(w_2)_j,\dots,(w_m)_j)=(1,2,\dots,m)$, with the latter holding in at least one coordinate.
A coordinate $j\in [N]$ where the latter condition holds is called \emph{active}, and each remaining coordinate is called \emph{fixed}.
When a single coordinate $j \in [N]$ is active, we call $w_1, \dots, w_m$ an \emph{axis line in direction $j$}.
\end{definition}

For $N = 2$, the axis lines in $[m]^2$ are the rows $(s, 1), \dots, (s, m)$ and the columns $(1, t), \dots, (m, t)$, and the only other combinatorial line is the main diagonal $(1, 1), \dots, (m, m)$.

\begin{theorem}[Hales--Jewett theorem~\cite{HJ63}; see also~\cite{She88}]\label{thm:hj}
For all integers $m \geq 2$ and $d \geq 1$, there exists an integer $N = \HJ(m, d) \geq 1$ such that every $d$-coloring of $[m]^N$ contains a monochromatic combinatorial line.
\end{theorem}

\section{Proof of Exponential Parallel Repetition}\label{sec:main}

In this section, we prove Theorem~\ref{thm:main}.
First, in Section~\ref{sec:cloning}, we define player cloning and deduce Theorem~\ref{thm:main} assuming that every game with value less than $1$ is refutable (Proposition~\ref{prop:refutable}).
This proposition is then proved in Sections~\ref{sec:refutable} and~\ref{sec:drop} using the Hales--Jewett theorem.

\subsection{Player Cloning and Refutability}\label{sec:cloning}

We begin by defining the player-cloning operation and the notion of refutability.

\begin{definition}[Player cloning and refutability]\label{def:clone}
Given a $k$-player game $G = (\mc X, \mc A, \mu, V)$, a subset $J\subseteq [k]$ of its players, and an integer $L \geq 1$, the \emph{cloned game} $D_J\up{L}(G)$ has $L$ copies of each player of $G$, each with the same question and answer sets as the corresponding player in $G$. It proceeds as follows:
\begin{enumerate}[label=\textup{(\arabic*)}]
  \item \textbf{Questions:} Sample questions for $J$ according to $\mu$, then independently draw questions $x_1, \dots, x_L\sim \mu$ conditioned on agreeing with those questions on $J$,\footnote{When $J = \emptyset$, the questions $x_1, \dots, x_L$ are drawn independently from $\mu$.} forming $(x_1, \dots, x_L)$ and giving the $Lk$ entries to the $Lk$ distinct players.
  
  \item \textbf{Winning:} An answer $(a_1, \dots, a_L)$ wins $(x_1, \dots, x_L)$ if and only if each $a_\ell$ wins $x_\ell$ in $G$ and $a_1, \dots, a_L$ agree on $J$.\footnote{Requiring all $L$ copies to share both the question and the answer on $J$ is equivalent to not duplicating the players in $J$ at all, keeping a single player for each element of $J$; we duplicate all players of $G$ for ease of notation.}
\end{enumerate}
A \emph{cloning transformation} $\mc T$ is a finite composition of zero or more cloning steps (with $J$ and $L$ chosen anew at each step), mapping $G$ to a cloned game $\mc T(G)$; for zero steps, $\mc T(G) = G$.
We call $G$ \emph{refutable} if some cloned game $\mc T(G)$ has a supported question with no winning answer.
\end{definition}

The next lemma records how player cloning interacts with game value, supported questions, and parallel repetition.

\begin{lemma}[Properties of player cloning]\label{lem:clone}
For every $k$-player game $G = (\mc X, \mc A, \mu, V)$, subset $J\subseteq [k]$ of its players, and integer $L \geq 1$, it holds that:
\begin{enumerate}[label=\textup{(\roman*)}]
  \item $\val\bigl(D_J\up{L}(G)\bigr) \geq \val(G)^L$.
  \item A question $(x_1, \dots, x_L) \in \mc X^L$ is supported in $D_J\up{L}(G)$ if and only if each $x_\ell$ is supported in $G$ and $x_1, \dots, x_L$ agree on $J$.
  \item For each $n\geq 1$, we have $D_J\up{L}(G^n) = \bigl(D_J\up{L}(G)\bigr)^n$, i.e., cloning commutes with $n$-fold repetition.
\end{enumerate}
\end{lemma}
\begin{proof}
For the first part, fix any optimal deterministic strategy $f$ for $G$ and have each of the $L$ copies in $D_J\up{L}(G)$ play $f$.
Since $f$ is deterministic, whenever $x_1, \dots, x_L$ agree on $J$, so do $f(x_1), \dots, f(x_L)$.
Conditioned on the random question tuple $r$ sampled for $J$, the $L$ copies win independently, each with probability $p(r) = \Pr_{x \sim \mu}[f(x) \text{ wins } x \mid x \text{ agrees with } r \text{ on } J]$.
By Jensen's inequality,
\[
  \val\bigl(D_J\up{L}(G)\bigr) \geq \E_r\bigl[p(r)^L\bigr] \geq \bigl(\E_r[p(r)]\bigr)^L = \val(G)^L.
\]
The second part is immediate from Definition~\ref{def:clone}.
The third part holds because the product distribution of $G^n$ makes conditioning on $J$ act independently in each coordinate, and the winning condition decomposes coordinatewise as well.
\end{proof}

The main step of the proof, proved in Sections~\ref{sec:refutable} and~\ref{sec:drop}, is the following proposition:

\begin{proposition}[Refutability]\label{prop:refutable}
For every $k \geq 2$, every $k$-player game $G$ with $\val(G) < 1$ is refutable.
\end{proposition}

Assuming this, we complete the proof of the main theorem:

\begin{proof}[Proof of Theorem~\ref{thm:main}]
Let $k \geq 2$, and let $G$ be a $k$-player game with $\val(G) < 1$.
By Proposition~\ref{prop:refutable}, some cloned game $H = \mc T(G)$ has a supported question $y$ with no winning answer.
Let $\mu_H$ be the question distribution of $H$, and let $T \geq 1$ be the product of the parameters $L$ across the steps of $\mc T$ (with $T = 1$ for zero steps).
Applying Lemma~\ref{lem:clone} across the steps of $\mc T$ shows that for all $n \geq 1$, we have $\val(G^n)^T \leq \val(\mc T(G^n)) = \val(H^n)$.
Since $H^n$ cannot be won whenever $y$ is sampled in any of its $n$ coordinates,
\[
  \val(H^n) \leq (1 - \mu_H(y))^n \leq \exp(-\mu_H(y) n),
\]
and therefore $\val(G^n) \leq \exp(-cn)$ with $c = \mu_H(y) / T > 0$.
\end{proof}

\subsection{From Consistency to Refutability}\label{sec:refutable}

Next, we prove Proposition~\ref{prop:refutable}.
For the remainder of Section~\ref{sec:main}, we fix $k \geq 2$ and a $k$-player game $G = (\mc X, \mc A, \mu, V)$.

Note that any cloned game $\mc T(G)$ is a $Tk$-player game consisting of $T \geq 1$ copies of the $k$ players of $G$, where $T$ is the product of the step parameters $L$ of $\mc T$ (with $T = 1$ for zero steps); we may label these $T$ copies in any order by $[T]$.
A question of $\mc T(G)$ is then a tuple $y = (x_1, \dots, x_T) \in \mc X^T$ and an answer is a tuple $b = (a_1, \dots, a_T) \in \mc A^T$.

To formalize the step-by-step synchronization idea from the proof overview (Section~\ref{sec:overview}), we call a pair $(i, u)$ with $i \in [k]$ and $u \in \mc X_i$ a \emph{player--question pair} of $G$, and track a set $C$ of such pairs on which different copies are required to answer consistently.

\begin{definition}[Consistency across copies]\label{def:consistent}
Given a question $y = (x_1, \dots, x_T) \in \mc X^T$ of a cloned game $\mc T(G)$, an answer $b = (a_1, \dots, a_T) \in \mc A^T$ to $y$ is \emph{consistent on} a player--question pair $(i, u)$ of $G$ if whenever $x_s$ and $x_t$ ($s, t \in [T]$) both give $u$ to player $i$, the answers $a_s$ and $a_t$ agree on player $i$; formally, this says that whenever $(x_s)_i=(x_t)_i=u$, it holds that $(a_s)_i=(a_t)_i$.

For a set $C\subseteq \bigcup_{i=1}^k \set{i}\times \mc X_i$ of player--question pairs of $G$, we say that $b$ is \emph{consistent on} $C$ if it is consistent on every pair in $C$.
\end{definition}

The next lemma, proved in Section~\ref{sec:drop}, shows that cloning can be used to drop one pair from the consistency requirement $C$ at a time.

\begin{lemma}[Dropping one pair]\label{lem:drop}
Let $C$ be a set of player--question pairs of $G$, and let $i \in [k]$ and $u \in \mc X_i$ be such that $(i,u)\not\in C$.
Suppose that some cloned game $\mc T(G)$ has a supported question $y$ with no winning answer that is consistent on $C \cup \set{(i, u)}$.
Then, some cloned game $\mc T'(G)$ has a supported question $y'$ with no winning answer that is consistent on $C$.
\end{lemma}

Repeatedly applying the above lemma, we prove our proposition:

\begin{proof}[Proof of Proposition~\ref{prop:refutable}]
Suppose that $\val(G) < 1$, and write $\supp(\mu) = \set{x_1, \dots, x_T}$ with $T=\abs{\supp(\mu)}$.
We may assume $T\geq 2$, or else the single supported question must not have a winning answer and the proposition holds trivially.

Now, in the game $G$ itself, each supported question may have a winning answer, so we pass to the cloned game $D_{\emptyset}\up{T}(G)$, and consider the question $y = (x_1, \dots, x_T) \in \mc X^T$ in its support, which asks all of $\supp(\mu)$ simultaneously.

Let $C = \set{(i, u) : i \in [k],\, u \in \mc X_i}$ be the set of all player--question pairs of $G$.
We claim that in $D_{\emptyset}\up{T}(G)$, no winning answer $b = (a_1, \dots, a_T)$ to $y$ is consistent on $C$.
Otherwise, define $f_i(u)$ for each $(i, u) \in C$ to be the common answer of player $i$ in $a_t$ across all $t \in [T]$ where $x_t$ gives $u$ to player $i$;\footnote{If no such $t$ exists, choose $f_i(u) \in \mc A_i$ arbitrarily.} then the strategy $f = (f_1, \dots, f_k)$ satisfies $f(x_t) = a_t$ for every $t\in [T]$, and hence wins every $x_t \in \supp(\mu)$, contradicting $\val(G) < 1$.

Since $C$ is finite, applying Lemma~\ref{lem:drop} repeatedly to remove the pairs in $C$ one at a time yields a cloned game of $G$ with a supported question having no winning answer consistent on $\emptyset$.
Every answer is consistent on $\emptyset$, so this question has no winning answer, and hence $G$ is refutable.
\end{proof}

\subsection{Dropping One Pair via Hales--Jewett}\label{sec:drop}

In this subsection, we prove Lemma~\ref{lem:drop}.
We start by describing an alternative viewpoint on cloning transformations, and define the grid game which shall be essential to the proof.

Consider any cloning transformation $\mc T$ on the game $G$, producing $\mc T(G)$ with copies indexed by $[T]$; this imposes a collection of pairwise \emph{agreements} of the form ``copies $s$ and $t$ agree on player $i$'' (with $s, t \in [T]$ and $i \in [k]$).\footnote{Defined inductively: zero steps impose no agreements, and applying $D_J\up{L}$ retains the existing agreements within each of the $L$ copies while requiring all $L$ copies to agree on $J$.}
We refer to these as the agreements of $\mc T$.
By induction on the steps of the cloning transformation, the same agreements determine both the support and the winning condition of $\mc T(G)$:
\begin{enumerate}[label=\textup{(\arabic*)}]
  \item a question $(x_1, \dots, x_T) \in \mc X^T$ is supported in $\mc T(G)$ if and only if every $x_t$ lies in $\supp(\mu)$ and $(x_1, \dots, x_T)$ satisfies the agreements of $\mc T$; and
  \item an answer $(a_1, \dots, a_T) \in \mc A^T$ wins $(x_1, \dots, x_T)$ in $\mc T(G)$ if and only if every $a_t$ wins $x_t$ in $G$ and $(a_1, \dots, a_T)$ satisfies the agreements of $\mc T$.
\end{enumerate}

With the above in mind, fix a cloning transformation $\mc T$ producing $\mc T(G)$ with $T\geq 2$ copies indexed by $[T]$, and let $N\geq 1$ be an integer.
To apply the Hales--Jewett theorem, we lift a cloned game $\mc T(G)$ to a high-dimensional grid game $\mc T^N(G)$,\footnote{While $G^n$ denotes parallel repetition of a game, $\mc T^N$ iterates the transformation $\mc T$.} defined as follows:

\begin{lemma}[The grid game]\label{lem:realize}
There exists a cloning transformation $\mc T^N$, producing a cloned game $\mc T^N(G)$, whose copies are indexed by $[T]^N$, such that the following holds:
A question or answer tuple on $[T]^N$ satisfies the agreements of $\mc T^N$ if and only if its restriction to every axis line (Definition~\ref{def:line}) of $[T]^N$ satisfies the agreements of $\mc T$.
\end{lemma}
\begin{proof}
Roughly, $\mc T^N(G)$ is constructed inductively by applying $\mc T$ itself $N$ times, at each step treating all existing copies of each player $i \in [k]$ as a single bundle so that $\mc T$ imposes its agreements along the new coordinate direction.

Formally, we induct on $N$.
For $N = 1$, take $\mc T^1 = \mc T$ (identifying $[T]^1$ with $[T]$), for which the unique axis line is $1, \dots, T$.

For $N \geq 2$, the induction hypothesis gives $H = \mc T^{N-1}(G)$ with copies indexed by $Z = [T]^{N-1}$.
Note that for each $i \in [k]$, we can view the $\abs{Z}$ copies of player $i$ in $H$ as a single bundle (and likewise within each copy of $H$ produced below).
Then, we obtain $\mc T^N$ as follows: start with the game $H$, and apply the steps of $\mc T$, replacing each step $D_J\up{L}$ by $D_{J'}\up{L}$, where $J'$ is the union of the bundles corresponding to the players in $J$.
Labeling the resulting $T$ copies of $H$ by $[T]$ (as in $\mc T(G)$) indexes the copies of $\mc T^N(G)$ by $Z \times [T] = [T]^N$, where the label $(z, t)$ denotes the copy $z \in Z$ within the copy $t \in [T]$ of $H$.

Each appended step $D_{J'}\up{L}$ retains existing agreements within each of its $L$ copies while requiring all $L$ copies to agree on the bundle of each player in $J$, i.e., at every $z \in Z$.
Hence a question or answer tuple on $[T]^N$ satisfies the agreements of $\mc T^N$ if and only if it satisfies those of $\mc T^{N-1}$ on the slice $Z \times \set{t}$ for each $t \in [T]$, and those of $\mc T$ on the sequence $(z, 1), \dots, (z, T)$ for each $z \in Z$.
These latter sequences are the axis lines in direction $N$, and by the induction hypothesis the slice condition holds if and only if the restriction to every axis line in directions $1, \dots, N - 1$ satisfies the agreements of $\mc T$, as desired.
\end{proof}

Next, we define a simple way to lift a question of the game $\mc T(G)$ to a question of $\mc T^N(G)$:
\begin{definition}[Coordinate extensions]\label{def:ext_ques}
    Given a question $y = (x_1, \dots, x_T) \in \mc X^T$ of $\mc T(G)$ and a coordinate $j \in [N]$, define its $j$\ts{th} \emph{coordinate extension} $\ext_j(y)$ to be the question of $\mc T^N(G)$ placing $x_t$ at every grid point $w \in [T]^N$ whose $j$\ts{th} coordinate is $t$.

    For an answer $b$ of $\mc T^N(G)$ and a point $w \in [T]^N$, we write $b(w) \in \mc A$ for the entry of $b$ at $w$.
\end{definition}

As an example, when $T = 3$ and $N = 2$, the extensions of $y = (x_1, x_2, x_3)$ repeat each entry across its row or down its column, respectively:
\[
  \ext_1(y) = \begin{pmatrix} x_1 & x_1 & x_1 \\ x_2 & x_2 & x_2 \\ x_3 & x_3 & x_3 \end{pmatrix},
  \qquad
  \ext_2(y) = \begin{pmatrix} x_1 & x_2 & x_3 \\ x_1 & x_2 & x_3 \\ x_1 & x_2 & x_3 \end{pmatrix}.
\]

\begin{lemma}[Lines in the grid game]\label{lem:lines}
Let $y = (x_1, \dots, x_T)$ be a supported question of $\mc T(G)$.
Then,
\begin{enumerate}[label=\textup{(\roman*)}]
  \item For every $j \in [N]$, the coordinate extension $\ext_j(y)$ is supported in $\mc T^N(G)$.
  \item For every combinatorial line $w_1, \dots, w_T$ in $[T]^N$ and every active coordinate $j$ of that line, if an answer $b$ wins $\ext_j(y)$ in $\mc T^N(G)$, then $(b(w_1), \dots, b(w_T))$ wins $y$ in $\mc T(G)$.
\end{enumerate}
\end{lemma}

\begin{proof}
Since $y$ is supported in $\mc T(G)$, each $x_t$ lies in $\supp(\mu)$ and $y$ satisfies the agreements of $\mc T$.
\begin{enumerate}[label=\textup{(\roman*)}]
  \item Along every axis line in direction $j$, the entries of $\ext_j(y)$ are $x_1, \dots, x_T$, which satisfy the agreements of $\mc T$; along every other axis line, $\ext_j(y)$ is constant, so all agreements hold trivially.
  By Lemma~\ref{lem:realize}, $\ext_j(y)$ satisfies the agreements of $\mc T^N$ and is therefore supported in $\mc T^N(G)$.
  
  \item We need to check that each $b(w_t)$ wins $x_t$ in $G$, and that the agreements of $\mc T$ hold along $w_1, \dots, w_T$. 
  
  First, because coordinate $j$ is active, each point $w_t$ ($t \in [T]$) has $j$\ts{th} coordinate $t$, so it receives $x_t$ under $\ext_j(y)$ and $b(w_t)$ wins $x_t$ in $G$.
  
  Second, whenever $\mc T$ requires copies $s$ and $t$ to agree on a player $i \in [k]$, walk from $w_s$ to $w_t$ by changing the active coordinates from $s$ to $t$ one coordinate at a time (for instance, on the main diagonal of $[T]^2$, move $(s, s) \to (t, s) \to (t, t)$).
  Each step moves from the $s$\ts{th} point to the $t$\ts{th} point of a single axis line, so by Lemma~\ref{lem:realize} the answer of player $i$ does not change along the walk, and $b(w_s)$ and $b(w_t)$ agree on player $i$.
  Thus $(b(w_1), \dots, b(w_T))$ wins $y$ in $\mc T(G)$. \qedhere
\end{enumerate}
\end{proof}

Finally, we complete the proof of the main lemma:

\begin{proof}[Proof of Lemma~\ref{lem:drop}]
Let $C$ be a set of player--question pairs of $G$, and let $i \in [k]$ and $u \in \mc X_i$ be such that $(i,u)\not\in C$.
Suppose that some cloned game $\mc T(G)$ has a supported question $y = (x_1, \dots, x_T)$ with no winning answer that is consistent on $C \cup \set{(i, u)}$.

Let $m$ be the number of indices $t \in [T]$ for which $x_t$ gives $u$ to player $i$.
If $m \leq 1$, every answer to $y$ is already consistent on $(i, u)$, so $\mc T'(G) = \mc T(G)$ and $y' = y$ suffice.

Assume $m \geq 2$ (so $T \geq 2$), and relabel the copies of $\mc T(G)$ so that $x_1, \dots, x_m$ are the entries of $y$ which give the question $u$ to player $i$.
Let $N = \HJ(m, \abs{\mc A_i})$ be given by Theorem~\ref{thm:hj}, and consider the game $\mc T^N(G)$ (Lemma~\ref{lem:realize}). 
Let $J$ consist of the copy of player $i$ at every point of the subgrid $[m]^N \subseteq [T]^N$.
We define the cloned game $\mc T'(G)$ and question $y'$ as:\footnote{In the proof, using a single transformation $\mc T^N$ as $\mc T'$ does not suffice since we a priori do not know which coordinate of the combinatorial line will be active. An $N$-copy cloning step allows us to play all of $\ext_1(y), \dots, \ext_N(y)$ in parallel.}
\[
  \mc T'(G) = D_J\up{N}\bigl(\mc T^N(G)\bigr)
  \qquad\text{and}\qquad
  y' = (\ext_1(y), \dots, \ext_N(y)).
\]
By Lemma~\ref{lem:lines}, each $\ext_j(y)$ is supported in $\mc T^N(G)$, and for every $w \in [m]^N$ all $N$ coordinates of $w$ lie in $[m]$, so every $\ext_j(y)$ gives $u$ to player $i$ at $w$.
Hence $\ext_1(y), \dots, \ext_N(y)$ agree on $J$, and $y'$ is supported in $\mc T'(G)$ by Lemma~\ref{lem:clone}.

Suppose, for the sake of contradiction, that $y'$ has a winning answer $b' = (b_1, \dots, b_N)$ in $\mc T'(G)$ that is consistent on $C$.
Since $b_1, \dots, b_N$ agree on $J$, at each point $w \in [m]^N$ player $i$ gives a common answer $\chi(w) \in \mc A_i$ across $b_1, \dots, b_N$.
By the Hales--Jewett theorem (Theorem~\ref{thm:hj}), the coloring $\chi: [m]^N \to \mc A_i$ has a monochromatic combinatorial line $w_1, \dots, w_m$ in $[m]^N$.
Extend it to a combinatorial line $w_1, \dots, w_T$ in $[T]^N$ by keeping every fixed coordinate unchanged and continuing every active coordinate from $1, \dots, m$ to $1, \dots, T$.

Now, pick an active coordinate $j \in [N]$ of this line, set $b = b_j$ (which wins $\ext_j(y)$ in $\mc T^N(G)$), and consider the tuple $(b(w_1), \dots, b(w_T)) \in \mc A^T$ as an answer to $y$ in the game $\mc T(G)$.
Then,
\begin{enumerate}[label=\textup{(\arabic*)}]
  \item By Lemma~\ref{lem:lines}, it wins $y$ in $\mc T(G)$.
  \item It is consistent on $(i, u)$: for each $t \in [m]$, the entry of player $i$ in $b(w_t)$ equals $\chi(w_t)$, which is the same for all $t \in [m]$ (since the combinatorial line is monochromatic); for $t>m$, no $x_t$ gives $u$ to player $i$.
  \item It is consistent on $C$: since $j$ is active, each $w_t$ receives $x_t$ under $\ext_j(y)$, so $(b(w_1), \dots, b(w_T))$ is the restriction of $b'$ to $T$ copies receiving $x_1, \dots, x_T$ under $y'$, and hence inherits consistency on $C$.
\end{enumerate}
Hence, $(b(w_1), \dots, b(w_T))$ wins $y$ in $\mc T(G)$ and is consistent on $C \cup \set{(i, u)}$, a contradiction.
\end{proof}


\bibliographystyle{alpha}
\bibliography{main}

\appendix

\newpage
\input{anti_corr.tex}
\clearpage
\input{qdep.tex}

\end{document}

%% file: anti_corr.tex
\section{Example: Refuting the Anti-Correlation Game}\label{app:anti-corr}

In this section, we illustrate player cloning and refutability (Proposition~\ref{prop:refutable}) on the $3$-player \emph{anti-correlation game}, giving a very simple proof of exponential parallel repetition.

\begin{definition}[Anti-correlation game~\cite{HY19, GHMRZ22, GMRZ22}; see also~\cite{HHR16}]\label{def:anti-corr}
The $3$-player \emph{anti-correlation game} $G$ has three players $P_1, P_2, P_3$ with binary question and answer sets $\set{0, 1}$, question distribution $\mu$ uniform over $\set{x_1, x_2, x_3}$, where
\[
  x_1 = (1, 0, 0), \qquad x_2 = (0, 1, 0), \qquad x_3 = (0, 0, 1),
\]
and winning condition requiring the two players receiving $0$ to output different bits (the answer of the player receiving $1$ is ignored).
\end{definition}

Note that every question $x_1, x_2, x_3$ has a winning answer on its own, yet $\val(G) = 2/3$.
Holmgren and Yang~\cite{HY19} showed that the non-signaling value of $G$ is $2/3$ as well, yet does not decrease at all under parallel repetition.
For classical strategies, exponential decay of $\val(G^n)$ was first proved in~\cite{GHMRZ22} via a much more complicated argument (see also~\cite{Mit25thesis}).
We prove the following:

\begin{proposition}\label{prop:anti-corr}
For all $n \geq 1$, it holds that $\val(G^n) \leq \exp(-n/216)$.
\end{proposition}

\begin{figure}[htbp]
\centering
\definecolor{acjfill}{RGB}{214, 228, 245}%
\definecolor{acjline}{RGB}{140, 168, 204}%
\definecolor{acrule}{RGB}{90, 90, 90}%
\definecolor{acsep}{RGB}{220, 224, 230}%
\begin{tikzpicture}[
  x=1cm, y=1cm,
  entry/.style={font=\small, inner sep=0pt},
  rlabel/.style={font=\footnotesize, text=black!70, anchor=east},
  tlabel/.style={font=\footnotesize, anchor=south},
  clabel/.style={font=\footnotesize, anchor=base},
  glabel/.style={font=\small, inner xsep=0pt, anchor=west},
  gsub/.style={font=\footnotesize, text=black!65, inner xsep=0pt, anchor=west},
  jbox/.style={fill=acjfill, draw=acjline, line width=0.35pt, rounded corners=1.8pt},
  tbl/.style={draw=acrule, line width=0.5pt},
  mid/.style={draw=acrule, line width=0.5pt},
  sep/.style={draw=acsep, line width=0.5pt}
]
\def\cw{0.50}
\def\rh{0.42}

\def\yZ{0}
\node[glabel] at (-4.65, \yZ - 0.14) {\textbf{Step 0:}\ $G_0=G$};
\node[gsub]   at (-4.65, \yZ - 0.56) {$3$ players};

\node[rlabel] at (0.35 - 0.55*\cw - 0.14, \yZ + 0*\rh) {$P_1$};
\node[rlabel] at (0.35 - 0.55*\cw - 0.14, \yZ - 1*\rh) {$P_2$};
\node[rlabel] at (0.35 - 0.55*\cw - 0.14, \yZ - 2*\rh) {$P_3$};

\foreach \idx/\xc/\bA/\bB/\bC/\rel in {
  1/0.35/1/0/0/{b_1 \neq c_1},
  2/1.75/1/0/0/{b_2 \neq c_2},
  3/3.25/0/0/1/{a_3 \neq b_3},
  4/4.65/0/0/1/{a_4 \neq b_4},
  5/6.25/0/1/0/{a_5 \neq c_5},
  6/7.65/0/0/1/{a_6 \neq b_6},
  7/9.15/0/1/0/{a_7 \neq c_7},
  8/10.55/0/0/1/{a_8 \neq b_8}
} {
  \begin{scope}[shift={(\xc, \yZ)}]
    \node[tlabel] at (0, 0.27) {$y_{\idx}$};
    \draw[tbl] (-0.55*\cw, 0.22) rectangle (0.55*\cw, -2*\rh - 0.22);
    \node[entry] at (0,  0*\rh) {$\bA$};
    \node[entry] at (0, -1*\rh) {$\bB$};
    \node[entry] at (0, -2*\rh) {$\bC$};
    \node[clabel] at (0, -2*\rh - 0.55) {$\rel$};
  \end{scope}
}

\draw[sep] (-4.65, -1.85) -- (11.15, -1.85);

\def\yA{-2.80}
\node[glabel] at (-4.65, \yA + 0.02) {\textbf{Step 1:}\ $G_1 = D_{J_1}(G_0)$};
\node[gsub]   at (-4.65, \yA - 0.38) {$6$ players};
\node[gsub]   at (-4.65, \yA - 0.74) {$J_1$: $P_1$};

\node[rlabel] at (1.05 - 1.0*\cw - 0.14, \yA + 0*\rh) {$P_1$};
\node[rlabel] at (1.05 - 1.0*\cw - 0.14, \yA - 1*\rh) {$P_2$};
\node[rlabel] at (1.05 - 1.0*\cw - 0.14, \yA - 2*\rh) {$P_3$};

\foreach \xc/\lbl/\aL/\aR/\bL/\bR/\cL/\cR/\rel in {
  1.05/{(y_1, y_2)}/1/1/0/0/0/0/{b_1 \neq c_1},
  3.95/{(y_3, y_4)}/0/0/0/0/1/1/{b_3 = b_4},
  6.95/{(y_5, y_6)}/0/0/1/0/0/1/{c_5 = b_6},
  9.85/{(y_7, y_8)}/0/0/1/0/0/1/{c_7 = b_8}
} {
  \begin{scope}[shift={(\xc - 1.5*\cw, \yA)}]
    \node[tlabel] at (1.5*\cw, 0.27) {$\lbl$};
    \path[jbox] (1*\cw - 0.19, -0.16) rectangle (1*\cw + 0.19, 0.16);
    \path[jbox] (2*\cw - 0.19, -0.16) rectangle (2*\cw + 0.19, 0.16);
    \draw[tbl] (0.5*\cw, 0.22) rectangle (2.5*\cw, -2*\rh - 0.22);
    \draw[mid] (1.5*\cw, 0.22) -- (1.5*\cw, -2*\rh - 0.22);
    \node[entry] at (1*\cw,  0*\rh) {$\aL$}; \node[entry] at (2*\cw,  0*\rh) {$\aR$};
    \node[entry] at (1*\cw, -1*\rh) {$\bL$}; \node[entry] at (2*\cw, -1*\rh) {$\bR$};
    \node[entry] at (1*\cw, -2*\rh) {$\cL$}; \node[entry] at (2*\cw, -2*\rh) {$\cR$};
    \node[clabel] at (1.5*\cw, -2*\rh - 0.55) {$\rel$};
  \end{scope}
}

\draw[sep] (-4.65, -4.65) -- (11.15, -4.65);

\def\yB{-5.60}
\node[glabel] at (-4.65, \yB + 0.02) {\textbf{Step 2:}\ $G_2 = D_{J_2}(G_1)$};
\node[gsub]   at (-4.65, \yB - 0.38) {$12$ players};
\node[gsub]   at (-4.65, \yB - 0.74) {$J_2$: both copies of $P_2$};

\begin{scope}[shift={(2.50 - 2.5*\cw, \yB)}]
  \node[tlabel] at (2.5*\cw, 0.27) {$(y_1, y_2, y_3, y_4)$};
  \path[jbox] (1*\cw - 0.19, -1*\rh - 0.16) rectangle (2*\cw + 0.19, -1*\rh + 0.16);
  \path[jbox] (3*\cw - 0.19, -1*\rh - 0.16) rectangle (4*\cw + 0.19, -1*\rh + 0.16);
  \draw[tbl] (0.5*\cw, 0.22) rectangle (4.5*\cw, -2*\rh - 0.22);
  \draw[mid] (2.5*\cw, 0.22) -- (2.5*\cw, -2*\rh - 0.22);
  \node[rlabel] at (0.5*\cw - 0.14,  0*\rh) {$P_1$};
  \node[rlabel] at (0.5*\cw - 0.14, -1*\rh) {$P_2$};
  \node[rlabel] at (0.5*\cw - 0.14, -2*\rh) {$P_3$};
  \foreach \c/\bit in {1/1, 2/1, 3/0, 4/0} \node[entry] at (\c*\cw,  0*\rh) {$\bit$};
  \foreach \c/\bit in {1/0, 2/0, 3/0, 4/0} \node[entry] at (\c*\cw, -1*\rh) {$\bit$};
  \foreach \c/\bit in {1/0, 2/0, 3/1, 4/1} \node[entry] at (\c*\cw, -2*\rh) {$\bit$};
  \node[clabel] at (2.5*\cw, -2*\rh - 0.55) {$c_1 \neq b_2$};
\end{scope}

\begin{scope}[shift={(8.40 - 2.5*\cw, \yB)}]
  \node[tlabel] at (2.5*\cw, 0.27) {$(y_5, y_6, y_7, y_8)$};
  \path[jbox] (1*\cw - 0.19, -1*\rh - 0.16) rectangle (2*\cw + 0.19, -1*\rh + 0.16);
  \path[jbox] (3*\cw - 0.19, -1*\rh - 0.16) rectangle (4*\cw + 0.19, -1*\rh + 0.16);
  \draw[tbl] (0.5*\cw, 0.22) rectangle (4.5*\cw, -2*\rh - 0.22);
  \draw[mid] (2.5*\cw, 0.22) -- (2.5*\cw, -2*\rh - 0.22);
  \foreach \c/\bit in {1/0, 2/0, 3/0, 4/0} \node[entry] at (\c*\cw,  0*\rh) {$\bit$};
  \foreach \c/\bit in {1/1, 2/0, 3/1, 4/0} \node[entry] at (\c*\cw, -1*\rh) {$\bit$};
  \foreach \c/\bit in {1/0, 2/1, 3/0, 4/1} \node[entry] at (\c*\cw, -2*\rh) {$\bit$};
  \node[clabel] at (2.5*\cw, -2*\rh - 0.55) {$c_5 = b_6$};
\end{scope}

\draw[sep] (-4.65, -7.45) -- (11.15, -7.45);

\def\yC{-8.40}
\node[glabel] at (-4.65, \yC + 0.02) {\textbf{Step 3:}\ $G_3 = D_{J_3}(G_2)$};
\node[gsub]   at (-4.65, \yC - 0.38) {$24$ players};
\node[gsub]   at (-4.65, \yC - 0.74) {$J_3$: copy $1$ of $P_3$, copy $2$ of $P_2$};

\begin{scope}[shift={(5.45 - 4.5*\cw, \yC)}]
  \node[tlabel] at (4.5*\cw, 0.27) {$y = (y_1, \dots, y_8)$};
  \path[jbox] (1*\cw - 0.19, -2*\rh - 0.16) rectangle (1*\cw + 0.19, -2*\rh + 0.16);
  \path[jbox] (2*\cw - 0.19, -1*\rh - 0.16) rectangle (2*\cw + 0.19, -1*\rh + 0.16);
  \path[jbox] (5*\cw - 0.19, -2*\rh - 0.16) rectangle (5*\cw + 0.19, -2*\rh + 0.16);
  \path[jbox] (6*\cw - 0.19, -1*\rh - 0.16) rectangle (6*\cw + 0.19, -1*\rh + 0.16);
  \draw[tbl] (0.5*\cw, 0.22) rectangle (8.5*\cw, -2*\rh - 0.22);
  \draw[mid] (4.5*\cw, 0.22) -- (4.5*\cw, -2*\rh - 0.22);
  \node[rlabel] at (0.5*\cw - 0.14,  0*\rh) {$P_1$};
  \node[rlabel] at (0.5*\cw - 0.14, -1*\rh) {$P_2$};
  \node[rlabel] at (0.5*\cw - 0.14, -2*\rh) {$P_3$};
  \foreach \c/\bit in {1/1, 2/1, 3/0, 4/0, 5/0, 6/0, 7/0, 8/0} \node[entry] at (\c*\cw,  0*\rh) {$\bit$};
  \foreach \c/\bit in {1/0, 2/0, 3/0, 4/0, 5/1, 6/0, 7/1, 8/0} \node[entry] at (\c*\cw, -1*\rh) {$\bit$};
  \foreach \c/\bit in {1/0, 2/0, 3/1, 4/1, 5/0, 6/1, 7/0, 8/1} \node[entry] at (\c*\cw, -2*\rh) {$\bit$};
  \node[clabel] at (4.5*\cw, -2*\rh - 0.55) {$c_1 \neq b_2,\quad c_5 = b_6,\quad c_1 = c_5,\quad b_2 = b_6$\ \ (unsatisfiable)};
\end{scope}
\end{tikzpicture}
\caption{Refuting the $3$-player anti-correlation game $G$ in three cloning steps.}
\label{fig:anti-corr}
\end{figure}
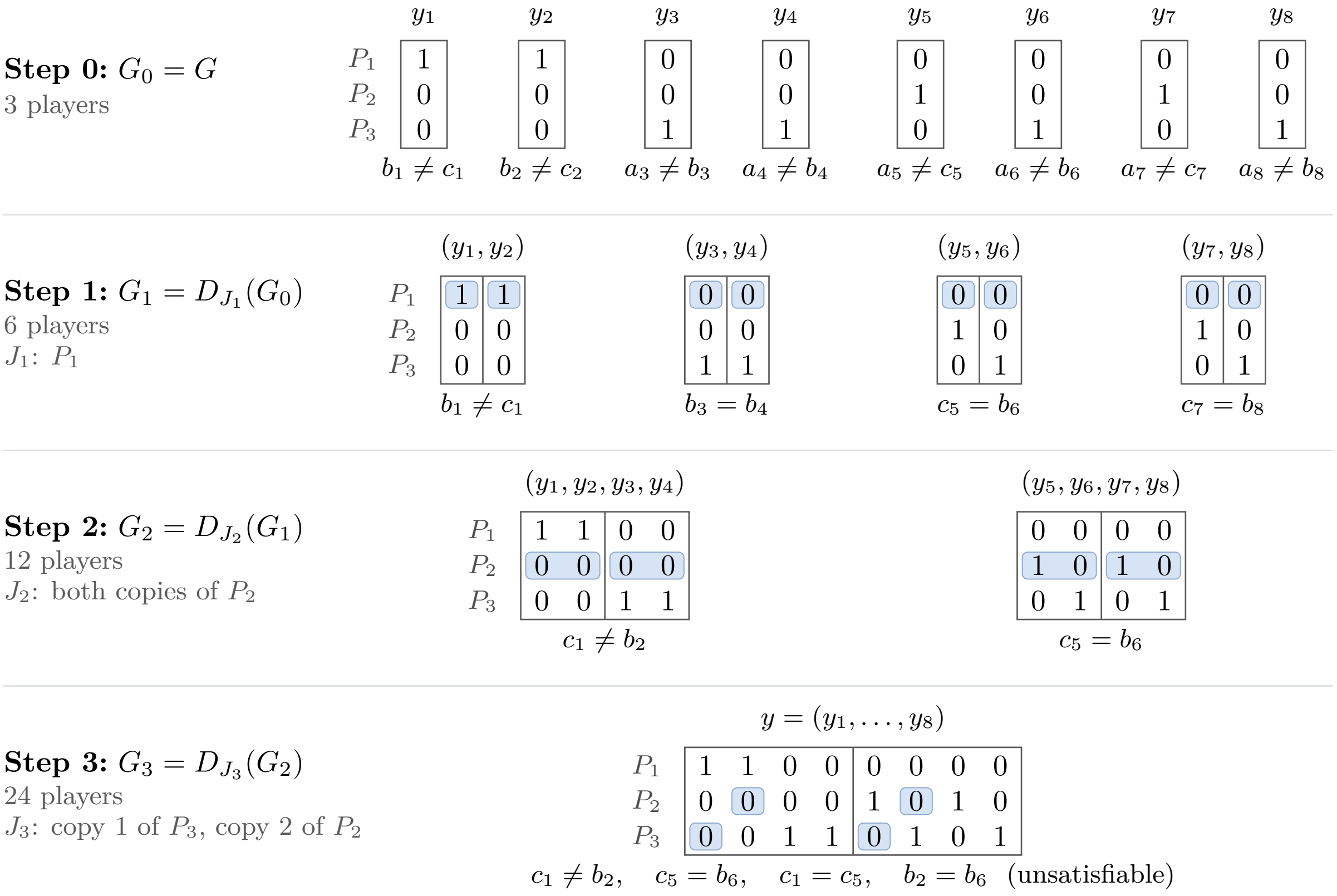

\begin{proof}
We refute $G$ using the three cloning steps shown in Figure~\ref{fig:anti-corr} (each with $L = 2$ copies, writing $D_J$ for $D_J\up{2}$; see Definition~\ref{def:clone}).
We start from eight supported questions $y_1, \dots, y_8$ of the game $G_0=G$ in Step~0.
For each $t\in [3]$, Step~$t$ pairs adjacent tables from Step~$t-1$ whose shaded $J_t$-entries agree across the vertical bar; by Lemma~\ref{lem:clone}, every resulting table is a supported question in $G_t = D_{J_t}(G_{t-1})$.

Denoting the answer in the column labeled $y_i$ by $(a_i, b_i, c_i) \in \set{0, 1}^3$, below each table we list constraints that any winning answer to that question must satisfy, using that winning in $G_t$ requires both halves to win in $G_{t-1}$ and to agree on the shaded players in $J_t$.
For example, the first table in Step~2 chains the constraints $b_1\neq c_1$ and $b_3=b_4$ with the agreement constraints $b_1=b_3$ and $b_2=b_4$ to form the new constraint $c_1\neq b_2$.
In the last step, we reach an unsatisfiable set of constraints, showing that $y = (y_1, \dots, y_8)$ has no winning answer in $G_3$.

A simple calculation shows that $\mu_{G_3}(y) = 1/27$.
The proof of Theorem~\ref{thm:main} shows that for all integers $n\geq 1$, we have $\val(G^n) \leq \bigl(1-\mu_{G_3}(y)\bigr)^{n/8} \leq \exp(-n/216)$.
\end{proof}

%% file: qdep.tex
\section{Necessity of Question-Size Dependence}\label{app:q-dep}

In this section, we show that for multiplayer games, the decay rate $c$ in Theorem~\ref{thm:main} must depend on the question-set sizes, even when the number of players is fixed, all answers are binary, and $\val(G)$ is bounded away from $1$.

\begin{theorem}\label{thm:q-dep}
For every $Q\geq 2^{2^{20}}$, there is a $6$-player game $G$ in which each player's question set has size at most $Q$ and answer set is $\set{0, 1}$, such that $\val(G) \leq 1 - 2^{-15}$, and for all integers $n \geq \log_2\log_2 Q$, it holds that
\[
  \val(G^n) \geq \exp\brac{-10\cdot  \frac{\log_2\log_2\log_2 Q}{\log_2\log_2 Q} \cdot n}.
\]
\end{theorem}

The proof proceeds in two steps.
First, in Section~\ref{app:reduction}, we show that adding three \emph{helper} players who observe the full question tuple lets us reduce any game's answers to $\set{0, 1}$, trading answer size for question size without decreasing the value of parallel repetitions, and keeping the game value bounded away from $1$.\footnote{This reduction essentially constructs a simple \emph{probabilistically checkable proof of proximity} (PCPP) by hand; we refer the reader to~\cite[Section~6]{Gem26} for this viewpoint.}
Second, in Section~\ref{app:base-game}, we apply this reduction to a simple $3$-player game whose decay rate shrinks as its answer size grows, yielding Theorem~\ref{thm:q-dep}.\footnote{One may instead use the $2$-player games of Feige and Verbitsky~\cite{FV02}, which yields Theorem~\ref{thm:q-dep} with $5$ players instead of $6$ (up to constants); we give an explicit $3$-player construction for completeness.}

\subsection{Trading Answer Size for Question Size}\label{app:reduction}

Throughout this subsection, we identify $\set{0, 1}$ with the field $\F_2$.
For a finite set $W$, we view $\F_2^W$ as the space of vectors $u = (u_w)_{w \in W}$ with entries in $\F_2$, equipped with coordinatewise addition.
Any element $w \in W$ can be encoded by the \emph{dictator} function $h: \F_2^W \to \F_2$ given by $h(u) = u_w$, which simply outputs the $w$\ts{th} coordinate of $u$.
We rely on a standard $3$-query dictatorship test.

\begin{theorem}[Dictatorship test~{\cite[Theorem~7.7]{Don14}}]\label{thm:dictator}
Let $W$ be a finite nonempty set.
For a function $h: \F_2^W \to \F_2$, consider the test that performs one of the following with probability $1/2$ each:
\begin{enumerate}[label=\textup{(\roman*)}]
  \item Sample $u, v \in \F_2^W$ uniformly and independently, let $(u_1,u_2,u_3)=(u,v,u+v)$, and accept if $h(u_1) + h(u_2) = h(u_3)$.
  \item For each $w \in W$, independently sample $((u_1)_w, (u_2)_w, (u_3)_w)$ uniformly from the $6$ not-all-equal triples in $\F_2^3$, and accept if $h(u_1), h(u_2), h(u_3)$ are not all equal.
\end{enumerate}
Every dictator function passes the above test with probability $1$.
Conversely, for every $\delta \in [0, 1]$, if a function $h:\F_2^W\to \F_2$ passes with probability at least $1 - \delta / 20$, then there exists $w \in W$ such that $\Pr_u[h(u) \neq u_w] \leq \delta$, where $u \in \F_2^W$ is uniform.
\end{theorem}

Note that the first test above is the Blum--Luby--Rubinfeld linearity test~\cite{BLR93}, which forces $h(u)$ to be close to a linear function $\sum_{w \in T} u_w$ for some $T \subseteq W$.
The second test is the Not-All-Equal test, which rules out $T = \emptyset$ and $\abs{T} \geq 2$, leaving a single coordinate $T = \set{w}$.

Using this test, we convert any $k$-player game $G$ into a binary-answer game by adding three players and enlarging the question sets.
To make each player $i$'s answer binary, we encode $a_i \in \mc A_i$ as a dictator: alongside $x_i$, we send a random vector $z \in \F_2^{\mc A_i}$ and ask only for the bit $z_{a_i}$.
To check that these encoded answers win $x$, imagine adding a helper player who sees the full question $x = (x_1, \dots, x_k)$ and outputs a winning answer $a = (a_1, \dots, a_k)$, which the verifier checks against each player's bit.
Roughly speaking, since each player $i$ still sees only $x_i$, the value remains bounded away from $1$ whenever $\val(G) < 1$, while in the repeated game the helper sees all $n$ question tuples and the players can simulate any $G^n$-strategy.
Finally, to make the helper's answer binary, we encode $a$ as a dictator as well, splitting the helper into three copies so the verifier can run the $3$-query test of Theorem~\ref{thm:dictator}.
Formally, we prove:

\begin{lemma}\label{lem:answer-red}
For every $k$-player game $G = (\mc X, \mc A, \mu, V)$, there is a $(k + 3)$-player game $H$ in which each player's answer set is $\set{0, 1}$ and question set has size at most $\abs{\mc X} \cdot 2^{\abs{\mc A}}$, such that $\val(H) \leq 1 - \frac{1 - \val(G)}{2400k}$, and for all integers $n\geq 1$, it holds that $\val(H^n) \geq \val(G^n)$.
\end{lemma}
\begin{proof}
Let $G = (\mc X, \mc A, \mu, V)$ be a $k$-player game.
The game $H$ is defined as follows: 
\begin{enumerate}[label=\textup{(\arabic*)}]
    \item Each player $i \in [k]$ receives $(x_i, z_i) \in \mc X_i \times \F_2^{\mc A_i}$ and each helper player $k + r$, for $r \in [3]$, receives $(x, u_r)$ with $x \in \mc X$ and $u_r \in \F_2^{\mc A}$. Note that each player's question set has size at most $\abs{\mc X} \cdot 2^{\abs{\mc A}}$.
    \item Each player's answer set is $\F_2$.
    \item To sample questions, draw $x = (x_1, \dots, x_k) \sim \mu$, and $z_i \in \F_2^{\mc A_i}$ uniformly and independently for each $i \in [k]$.
    Also, draw $(u_1, u_2, u_3) \in (\F_2^{\mc A})^3$ by performing one of the following four steps, each with probability $1/4$:
    \begin{enumerate}[label=\textup{(\roman*)}]
      \item \textbf{Symmetry:} Draw $u \in \F_2^{\mc A}$ uniformly, and set $(u_1, u_2, u_3) = (u, u, u)$.
      \item \textbf{Dictatorship test queries:} Draw $(u_1, u_2, u_3) \in (\F_2^{\mc A})^3$ from the test of Theorem~\ref{thm:dictator} on $\F_2^{\mc A}$.
      \item \textbf{Validity:} Draw $u \in \F_2^{\mc A}$ uniformly, and set $(u_1, u_2, u_3) = (u, u + v, u)$, where $v \in \F_2^{\mc A}$ has entries $v_a = V(x, a)$ for $a \in \mc A$ (masking with $u$ keeps $u + v$ uniform).
      \item \textbf{Consistency:} Draw $i \in [k]$ and $u \in \F_2^{\mc A}$ uniformly and independently, and set $(u_1, u_2, u_3) = (u, u + \bar{z}_i, u)$, where $\bar{z}_i \in \F_2^{\mc A}$ has entries $(\bar{z}_i)_a = (z_i)_{a_i}$ for $a \in \mc A$.
    \end{enumerate}

    \item Answers $b_1, \dots, b_k \in \F_2$ (from players $1, \dots, k$) and $c_1, c_2, c_3 \in \F_2$ (from the three helpers) win if and only if there exists $a = (a_1, \dots, a_k) \in \mc A$ with $V(x, a) = 1$ such that $b_i = (z_i)_{a_i}$ for all $i \in [k]$ and $c_r = (u_r)_a$ for all $r \in [3]$.
\end{enumerate}

First, we verify that $\val(H^n) \geq \val(G^n)$.
Fix any deterministic strategy for $G^n$, and do the following in $H^n$: each player $i \in [k]$ applies this strategy to $(x_i\up{1}, \dots, x_i\up{n}) \in \mc X_i^n$ to obtain $(a_i\up{1}, \dots, a_i\up{n}) \in \mc A_i^n$, and outputs $(z_i\up{j})_{a_i\up{j}}$ in each coordinate $j \in [n]$; each helper $k + r$, for $r \in [3]$, observes $(x\up{1}, \dots, x\up{n}) \in \mc X^n$, computes $a\up{j} = (a_1\up{j}, \dots, a_k\up{j})$, and outputs $(u_r\up{j})_{a\up{j}}$ in each coordinate $j\in [n]$.
Whenever the strategy for $G^n$ wins every coordinate, we have $V(x\up{j}, a\up{j}) = 1$ for all $j \in [n]$, so the players win $H^n$ as well.

\medskip

Next, we bound $\val(H)$.
For this, fix deterministic strategies $f_i: \mc X_i \times \F_2^{\mc A_i} \to \F_2$ ($i \in [k]$) and $h_r: \mc X \times \F_2^{\mc A} \to \F_2$ ($r \in [3]$) for the game $H$.
Define a deterministic strategy $g = (g_1, \dots, g_k)$ for $G$ as follows: let $g_i(x_i)$ be the unique $a_i \in \mc A_i$ with $\Pr_z[f_i(x_i, z) = z_{a_i}] > 3/4$ over uniform $z \in \F_2^{\mc A_i}$ if one exists, and arbitrary otherwise (uniqueness holds as $\Pr_z[z_{a_i} = z_{a'_i}] = 1/2$ for $a_i \neq a'_i$).

We claim that for every $x \in \supp(\mu)$, if the strategy wins $H$ (conditioned on $x$) with probability greater than $1 - \frac{1}{2400k}$, then $V(x, g(x)) = 1$.
Assuming this, writing $p = \Pr_{x \sim \mu}[V(x, g(x)) = 1] \leq \val(G)$, the strategy wins $H$ with probability at most
\[
  p + (1 - p)\brac{1 - \frac{1}{2400k}} = 1 - \frac{1 - p}{2400k} \leq 1 - \frac{1 - \val(G)}{2400k}.
\]
To prove the claim, fix $x \in \supp(\mu)$ conditioned on which the strategy wins $H$ with probability greater than $1 - \frac{1}{2400k}$, and write $h_r(u)$ for $h_r(x, u)$.
Setting $\eps = \frac{1}{600k}$, in each of steps~\textup{(i)}--\textup{(iv)} the strategy wins with probability greater than $1 - \eps$:

\begin{itemize}
  \item In~\textup{(i)}, winning forces $c_1 = c_2 = c_3$, so $\Pr_u[h_r(u) \neq h_1(u)] \leq \eps$ for each $r \in \set{2, 3}$, where $u \in \F_2^{\mc A}$ is uniform.
  
  \item In~\textup{(ii)}, both $u_2$ and $u_3$ are uniform on $\F_2^{\mc A}$, so by the first item and a union bound, with probability at least $1 - 3\eps \geq 1 - 1/200$, the strategy wins while $h_2(u_2) = h_1(u_2)$ and $h_3(u_3) = h_1(u_3)$. Whenever this happens, winning gives some $a' \in \mc A$ with $h_1(u_r) = c_r = (u_r)_{a'}$ for all $r \in [3]$, so $h_1$ agrees on $u_1, u_2, u_3$ with the dictator $u \mapsto u_{a'}$ and therefore passes the test of Theorem~\ref{thm:dictator} (dictators pass the test with probability $1$). Thus $h_1$ passes the dictatorship test with probability at least $1 - 1/200$; applying Theorem~\ref{thm:dictator} with $\delta = 1/10$ yields some $a = (a_1, \dots, a_k) \in \mc A$ with $\Pr_u[h_1(u) \neq u_a] \leq 1/10$, and hence $\Pr_u[h_2(u) \neq u_a] \leq 1/10 + \eps$ by the first item. Henceforth, we fix this $a\in \mc A$.

  \item In~\textup{(iii)}, both $u$ and $u + v$ are uniform on $\F_2^{\mc A}$, so by the second item and a union bound, with probability at least $1 - \eps - 1/10 - (1/10 + \eps) > 0$, the strategy wins while $h_1(u) = u_a$ and $h_2(u + v) = (u + v)_a$.
  Whenever this happens, winning gives some $a' \in \mc A$ with $V(x, a') = 1$, $c_1 = u_{a'}$, and $c_2 = (u + v)_{a'}$, so
  \[
    1 = v_{a'} = c_1 + c_2 = u_a + (u + v)_a = v_a = V(x, a),
  \]
  and hence $V(x, a) = 1$.

  \item Fix any $i \in [k]$, and condition on step~\textup{(iv)} choosing $i$; then the strategy wins with probability greater than $1 - k\eps$, while $z_i \in \F_2^{\mc A_i}$ is uniform and both $u$ and $u + \bar{z}_i$ are uniform on $\F_2^{\mc A}$.
  By the second item and a union bound, with probability at least $1 - k\eps - 1/10 - (1/10 + \eps) > 3/4$, the strategy wins while $h_1(u) = u_a$ and $h_2(u + \bar{z}_i) = (u + \bar{z}_i)_a$.
  Whenever this happens, winning gives some $a' \in \mc A$ with $b_i = (z_i)_{a'_i}$, $c_1 = u_{a'}$, and $c_2 = (u + \bar{z}_i)_{a'}$, so
  \[
    f_i(x_i, z_i) = b_i = c_1 + c_2 = u_a + (u + \bar{z}_i)_a = (z_i)_{a_i}.
  \]
  Thus $\Pr_{z_i}[f_i(x_i, z_i) = (z_i)_{a_i}] > 3/4$, so $g_i(x_i) = a_i$.
\end{itemize}
Since this holds for all $i \in [k]$, we have $g(x) = a$ and thus $V(x, g(x)) = 1$, completing the proof.
\end{proof}

\subsection{A Game with Answer-Size Dependence}\label{app:base-game}

To deduce Theorem~\ref{thm:q-dep}, we apply Lemma~\ref{lem:answer-red} to a simple $3$-player game whose decay rate shrinks as its answer size grows; this construction directly generalizes the $3$-player anti-correlation game from Appendix~\ref{app:anti-corr} (the case $m = 1$).

\begin{lemma}\label{lem:large-ans}
For every integer $m \geq 1$, there is a $3$-player game $P_m = (\mc X, \mc A, \mu, V)$ with $\mc X = \set{0,1}^3$, $\abs{\mc A} < 2^{9m}$, $\val(P_m) = 2/3$, and $\val(P_m^{3m}) \geq \frac{2}{9m}$.
\end{lemma}
\begin{proof}
In the game $P_m$, the questions to the players are drawn from the set $\set{(1,0,0), (0,1,0), (0,0,1)}$ uniformly at random.
Each player outputs an $m$-element subset of $[3m-1]$, and they win if and only if the two players receiving $0$ output disjoint sets.
Clearly $\abs{\mc A} = \binom{3m - 1}{m}^3 < 2^{9m}$.

We show this game has value $2/3$:
The strategy where players $1$ and $2$ always output $[m]$ and player $3$ always outputs $[2m]\setminus [m]$ wins with probability $2/3$, and hence $\val(P_m) \geq 2/3$.
On the other hand, for any deterministic strategy, consider the three sets output on question $0$ by the three players; each has size $m$ and lies inside the set $[3m-1]$, so they cannot be pairwise disjoint. Hence, the strategy loses on at least one of the three supported questions, and $\val(P_m) \leq 2/3$.

Next, consider the game $P_m^{3m}$.
Index the coordinates by $t \in \set{0}\cup[3m-1]$, and let $S_i \subseteq \set{0}\cup[3m-1]$ be the set of coordinates in which player $i \in [3]$ receives $1$; the sets $S_1, S_2, S_3$ are pairwise disjoint.
Each player $i$ knows $S_i$, and does the following: if $\abs{S_i} = m$, in each coordinate $t\not\in S_i$, they output the shift $S_i - t = \set{(s - t) \bmod 3m : s \in S_i}$ (noting that $0 \not\in S_i - t$); they answer arbitrarily otherwise.
Whenever $\abs{S_1} = \abs{S_2} = \abs{S_3} = m$, in every coordinate $t\in \set{0}\cup[3m-1]$ the two players receiving $0$ output disjoint shifts $S_i - t$ and win; hence,
\[
  \val(P_m^{3m})
  \geq \frac{(3m)!}{(m!)^3\, 3^{3m}}
  = \frac{2}{9} \prod_{j=2}^m \Bigl(1 - \frac{1}{3j}\Bigr)\Bigl(1 - \frac{2}{3j}\Bigr)
  \geq \frac{2}{9} \prod_{j=2}^m \Bigl(1 - \frac{1}{j}\Bigr)
  = \frac{2}{9m}. \qedhere
\]
\end{proof}

Combining the above results, we prove the main theorem of this section:

\begin{proof}[Proof of Theorem~\ref{thm:q-dep}]
Let $Q\geq 2^{2^{20}}$, and let $m = \lfloor (\log_2\log_2 Q)/10\rfloor \geq 2$.
Applying Lemma~\ref{lem:answer-red} to the game $P_m$ in Lemma~\ref{lem:large-ans}, we obtain a $6$-player game $G$ such that:
\begin{enumerate}[label=\textup{(\arabic*)}]
    \item Each player's answer set is $\set{0,1}$ and question set has size at most $8\cdot 2^{2^{9m}} \leq 2^{2^{10m}} \leq Q$.
    \item $\val(G) \leq 1 - \frac{1/3}{7200} < 1 - 2^{-15}$.
    \item $\val(G^{3m}) \geq \val(P_m^{3m}) \geq \frac{2}{9m} \geq \frac{1}{\log_2\log_2 Q}$.
\end{enumerate}
For any integer $n \geq \log_2\log_2 Q$, setting $t = \lceil n/(3m) \rceil \leq 2n / (3m) \leq 10n/\log_2\log_2 Q$, we have
\[ \val(G^n) \geq \val(G^{3mt}) \geq \val(G^{3m})^t \geq \exp\brac{-10\cdot  \frac{\log_2\log_2\log_2 Q}{\log_2\log_2 Q} \cdot n}. \qedhere
\]
\end{proof}